\documentclass[aps,prl,twocolumn,superscriptaddress,nofootinbib,longbibliography]{revtex4-2}
\usepackage{amsmath,amssymb,amsthm}
\usepackage{graphicx}
\usepackage[colorlinks=true,linkcolor=blue,citecolor=blue,urlcolor=blue]{hyperref}
\usepackage{xcolor}

\newtheorem{theorem}{Theorem}
\newtheorem{corollary}{Corollary}

\newcommand{\cd}[1]{\left\| #1 \right\|}   
\newcommand{\sgn}{\operatorname{sgn}}

\begin{document}

\title{Curvature-modified Bell's inequality}

\author{David H. Oaknin}
\affiliation{Rafael Ltd, IL-31021 Haifa, Israel}
\author{Joseph Blazer}
\affiliation{Department of Physics and Astronomy, and Center for Quantum Information Science \& Technology, University of Southern California, Los Angeles, California 90089, USA}
\author{Amir Kalev}
\affiliation{Department of Physics and Astronomy, and Center for Quantum Information Science \& Technology, University of Southern California, Los Angeles, California 90089, USA}
\affiliation{Information Sciences Institute, University of Southern California, Arlington, VA 22203, USA}
\author{Itay Hen}
\email[Corresponding Author:~]{itayhen@isi.edu}
\affiliation{Department of Electrical and Computer Engineering, University of Southern California, Los Angeles, California 90089, USA}
\affiliation{Department of Physics and Astronomy, and Center for Quantum Information Science \& Technology, University of Southern California, Los Angeles, California 90089, USA}
\affiliation{Information Sciences Institute, University of Southern California, Marina del Rey, CA 90292, USA}

\date{\today}

\begin{abstract}
We study Bell-type constraints on pairwise correlations in tripartite
games played on curved manifolds. We find that curvature modifies Bell's inequality, which takes on a geometric interpretation: on a curved
surface the bound obeyed by the game is raised by $2\rho/\pi$, with
$\rho$ set by the total curvature enclosed by the triangle joining the
parties. On a surface, a single set of correlations taken with fixed
detectors can reveal the enclosed curvature even when those
correlations obey Bell's inequality; in three or more dimensions, only
a violation can reveal it. We discuss implications for Bell experiments.
\end{abstract}

\maketitle

\section{Introduction}

Bell's theorem is widely recognized as one of the most fundamental
results in studies on quantum foundations. Under very generic intuitive assumptions, it bounds certain combinations of correlations
between binary random variables that share a joint probability
distribution~\cite{EPR1935,Bell1964}. These bounds, however, are violated by
the predictions of quantum theory for experiments performed on pairs of maximally entangled qubits. 

Bell's original bound relates pairwise correlations between three binary variables:
\begin{equation}\label{eq:bell}
\left|E_{AB}+E_{AC}\right|\le 1+E_{BC}.
\end{equation}
Equation~\eqref{eq:bell} with its permutations, the three-variable
compatibility inequality in Bell's three-term form, is necessary for
three two-valued quantities to have a joint probability distribution,
and it is also sufficient~\cite{SuppesZanotti1981,Fine1982,Pitowsky1989}.
We call it Bell's inequality for short.

In this paper we revisit this inequality for the binary outputs of three
detectors located on a manifold, propose a geometric
interpretation of it, and show that curvature modifies it. Three
parties compare the binary outputs of directional detectors on vectors randomly oriented at emission and parallel-transported between them. On a plane,
Eq.~\eqref{eq:bell} is then the triangle inequality for arcs between
three points on a circle. On a curved surface the bound changes. Let
$\alpha$ be the holonomy angle associated with a closed curve joining the locations of the three detectors on a manifold, that is, the angle
by which a vector is rotated when parallel-transported once around it. If
the curve bounds a disk, $\alpha$ is the total curvature enclosed,
and for a triangle with geodesic edges it is the excess of the angle sum over
$\pi$. The correlations recorded in the game then obey the
curvature-modified Bell inequality
\begin{equation}\label{eq:main}
\left|E_{AB}+E_{AC}\right|-E_{BC}\le 1+\frac{2\rho}{\pi},
\end{equation}
where $\rho\in[0,\pi]$ is the magnitude of $\alpha$, and the bound is
attained. Equation~\eqref{eq:bell} holds for any three
jointly distributed quantities; when the loop holonomy is nonzero, the
game can produce correlations with no joint distribution.

The data can establish more than this bound suggests, in a way that
differs between two and higher dimensions. Take the record 
$(E_{AB},E_{BC},E_{CA})=(0,0,0)$, all three correlations zero, 
obtained with the detectors held fixed. It satisfies Eq.~\eqref{eq:bell}. 
On a surface it nevertheless forces $\rho=\pi/2$. In three dimensions the
same record is produced with no holonomy at all, by three mutually
perpendicular detectors. Carrying the detector
directions to one site turns a set of correlations into a chain of arcs
of prescribed lengths that must run from a direction $u$ to its image
$Hu$ under the holonomy. On a surface the chain lies on a circle, where
arcs can only add with signs, and the lengths obey an equation. On the
sphere of directions available in three or more dimensions the chain
can bend, and the lengths obey only the inequalities of a spherical
polygon~\cite{KapovichMillson1999,MondelloPanov2016}. We determine the
recorded correlations exactly in both cases. The inequalities that
bound them are slices of the known cycle
conditions~\cite{CHSH1969,Fine1982,Araujo2013}; what is new is their
exact realization by transport and what it permits one to infer.

\section{The three-party game setup}\label{sec:game}

We consider a Bell-type game played by three parties, Alice, Bob and
Charlie, who are located at the corners $A$, $B$ and $C$ of a triangle
on a two-dimensional oriented Riemannian manifold (Fig.~\ref{fig:sphere};
the game on a plane is drawn in Fig.~\ref{fig:plane} of the
Supplementary Material).
Each pair of corners is joined by a fixed curve, an edge, not necessarily a geodesic. Each party has (i) an oven
that generates random unit vectors $\vec\lambda$, uniformly distributed
on the circle of its tangent directions, two copies at a time, and (ii) a
directional detector with direction $\vec n$ (we write $\vec a$,
$\vec b$, $\vec c$ for Alice, Bob and Charlie), which produces a binary
output for each detected vector,
\begin{equation}\label{eq:response}
S_N(\vec n,\vec\lambda)=\sgn\,\vec n\cdot\vec\lambda .
\end{equation}
The rule is deterministic and local: the output is determined by the
local vectors $\vec n$ and $\vec\lambda$ alone. In each round one pair
of parties $\{N,M\}$ is active. The oven at $N$ generates a pair of
identical vectors. One copy is detected at $N$. The other is sent to
$M$ along the edge by parallel transport with respect to the
Levi-Civita connection, arrives as $\vec\lambda_{M\leftarrow N}$, and is
detected there. After many rounds a referee evaluates, for each pair,
the correlation
$E_{NM}=\langle S_N(\vec n,\vec\lambda)\,S_M(\vec
m,\vec\lambda_{M\leftarrow N})\rangle$.

Each party measures angles counterclockwise from a local ``angular
zero,'' and the detector at $N$ points at angle $\theta_N$. Parallel
transport preserves angles and orientation, so transport from $N$ to
$M$ shifts angles by a constant $\tau_{MN}$, with $\tau_{NM}=-\tau_{MN}$.
The individual shifts depend on the arbitrary zeros. Their sum around
the triangle $A\to B\to C\to A$,
\begin{equation}\label{eq:h}
\alpha=\tau_{BA}+\tau_{CB}+\tau_{AC}\pmod{2\pi},
\end{equation}
does not: it is the holonomy of the triangle
[Fig.~\ref{fig:sphere}(b)]. If
the triangle bounds a disk $D$ and is traversed counterclockwise,
$\alpha=\int_D K\,dA \pmod{2\pi}$ with $K$ the Gaussian curvature; for
geodesic edges this is the sum of the interior angles minus
$\pi$~\cite{doCarmo}. We write
$\cd{x}=\min_{k\in\mathbb{Z}}|x-2\pi k|\in[0,\pi]$ for the distance of
an angle from zero on the circle, and $\rho=\cd{\alpha}$.

Prior to the game Bob and Charlie may calibrate their angular zeros
with Alice's. With Alice's detector at her zero, each turns his
detector until its outputs on vectors
exchanged with Alice are fully correlated with hers, and calls that
direction zero. Then $\tau_{BA}=\tau_{CA}=0$, and Eq.~\eqref{eq:h}
leaves $\tau_{CB}=\alpha$. On a flat plane, if Bob is calibrated with
Alice and Charlie is calibrated with Alice, then Bob and Charlie are
calibrated between themselves. On a curved manifold they are off by the
holonomy.

Let $\delta_{NM}=\theta_N+\tau_{MN}-\theta_M$ be the angle of $N$'s
detector direction after transport to $M$, measured from $M$'s detector
direction. With $\mu$ the angle of $\vec\lambda$ from $\vec n$, which
is uniform, the two outputs are $\sgn\cos\mu$ and
$\sgn\cos(\mu+\delta_{NM})$. They differ when $\mu$ falls in one of two
arcs of length $\cd{\delta_{NM}}$. Hence
\begin{equation}\label{eq:pair}
E_{NM}=1-\frac{2}{\pi}\cd{\delta_{NM}},
\end{equation}
the familiar linear dependence of the correlation on the angle between
the detector directions~\cite{Bell1964,GoemansWilliamson1995}. Since
$\delta_{MN}=-\delta_{NM}$, it does not matter which of the two parties
draws the random vectors. We label the edges in loop order, $e=1,2,3$
for $AB$, $BC$, $CA$, with $\delta_1=\delta_{AB}$,
$\delta_2=\delta_{BC}$, $\delta_3=\delta_{CA}$ and
$E_e=1-2\cd{\delta_e}/\pi$. Adding the three definitions and using
Eq.~\eqref{eq:h},
\begin{equation}\label{eq:sum}
\delta_1+\delta_2+\delta_3=\alpha \pmod{2\pi}.
\end{equation}
This is the only constraint: any $\delta_1$ and $\delta_2$ are realized
by $\theta_A=0$, $\theta_B=\tau_{BA}-\delta_1$,
$\theta_C=\theta_B+\tau_{CB}-\delta_2$. With calibrated zeros,
$\delta_1$ and $\delta_3$ are the coordinate differences
$\theta_A-\theta_B$ and $\theta_C-\theta_A$, while
$\delta_2=\theta_B-\theta_C+\alpha$. We distinguish two ways of
playing. With \emph{fixed detector directions} the three detectors keep
one orientation throughout. With \emph{mixed detector directions} the
orientations are redrawn from round to round from a distribution that
does not depend on which pair is active; the recorded correlations are
then averages of fixed-direction triples.

\section{The tripartite game played on a plane}\label{sec:flat}

We begin with the three parties at the vertices of a triangle on the
flat plane, or more generally any triangle with $\alpha=0$. Transport from $B$ to $C$ directly and by way of $A$
then agree, so the three detector directions can be carried to Alice's
site, where they sit at angles $\psi_N=\theta_N+\tau_{AN}$, and
$\delta_{NM}=\psi_N-\psi_M$ for all three pairs. The recorded
correlations are those of three functions $S_N$ of a single random
vector $\vec\lambda$. A Bell-type inequality then follows from the
identity
\begin{equation}\label{eq:identity}
S_AS_B+S_AS_C=S_AS_B\left[1+S_BS_C\right],
\end{equation}
where we used $S_B^2=1$. Averaging over $\vec\lambda$ and using
$|S_AS_B|=1$ and $1+S_BS_C\ge0$ gives Eq.~\eqref{eq:bell}. With its permutations it reads, for signs
$s_e=\pm1$,
\begin{equation}\label{eq:compat}
s_1E_1+s_2E_2+s_3E_3\le 1\quad\text{whenever}\quad s_1s_2s_3=-1,
\end{equation}
and the four inequalities bound a tetrahedron in the space of
correlation triples [Fig.~\ref{fig:region}(a)].

Presented this way, the inequality is a geometric statement. 
In terms of the arc distances $d_e=\cd{\delta_e}$ between
the points $\psi_A,\psi_B,\psi_C$ on the unit circle,
Eq.~\eqref{eq:compat} reads $d_1\le d_2+d_3$ and permutations, together
with $d_1+d_2+d_3\le2\pi$: the triangle inequality for arcs on a
circle, and the bound of their total by the circumference. Three points
on a circle always satisfy one of these four relations with equality,
since either one of them lies on the shorter arc between the other two
or the three shorter arcs cover the circle. The linear
correlation~\eqref{eq:pair} thus saturates at least one of the four
inequalities~\eqref{eq:compat}, though not necessarily
Eq.~\eqref{eq:bell} itself. With
fixed detector directions the recorded triple lies on the surface of
the tetrahedron, and its interior is reached only by mixing.

\section{The tripartite game played on curved manifolds}\label{sec:curved}

\begin{figure}[t]
\includegraphics[width=0.47\columnwidth,trim=0 189pt 0 0,clip]{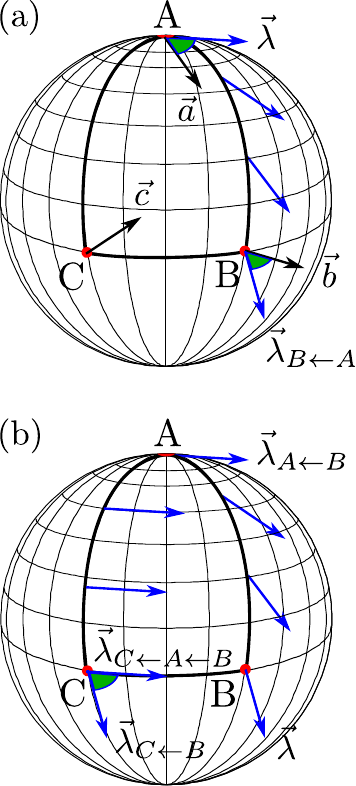}\hfill
\includegraphics[width=0.47\columnwidth,trim=0 0 0 188pt,clip]{Sphere-Geo.pdf}
\caption{\label{fig:sphere}Alice, Bob and Charlie at the vertices of a
geodesic triangle on a sphere. (a) Alice parallel-transports a tangent
unit vector $\vec\lambda$ to Bob along the geodesic connecting them.
(b) If two copies of a vector are sent from $B$ to $C$, one along the
edge $BC$ and the other via $A$, the two incoming vectors at $C$ differ
by the holonomy angle $\alpha$, the total curvature enclosed by the
triangle.}
\end{figure}

Let us next examine the constraints that arise when the parties are
located on a curved manifold, such as the sphere of
Fig.~\ref{fig:sphere}. When $\alpha\ne0$, two copies of a vector sent
from $B$ to $C$, one along the edge $BC$ and the other by way of $A$,
arrive rotated relative to each other by $\alpha$
[Fig.~\ref{fig:sphere}(b)]. There is then no site to which all three detector directions can be
carried consistently, and the flat-space argument fails. We work
instead with Eq.~\eqref{eq:sum}.

\begin{theorem}\label{thm:bounds}
On a triangle with holonomy $\alpha$, $\rho=\cd{\alpha}$, every choice
of detector directions and of signs $s_e=\pm1$ gives
\begin{equation}\label{eq:bounds}
s_1E_1+s_2E_2+s_3E_3\le
\begin{cases}
3-2\rho/\pi, & s_1s_2s_3=+1,\\[1mm]
1+2\rho/\pi, & s_1s_2s_3=-1,
\end{cases}
\end{equation}
and each bound is attained for some fixed detector directions.
\end{theorem}
\begin{proof}
Since $\cd{x+\pi}=\pi-\cd{x}$, Eq.~\eqref{eq:pair} gives
$-E_e=1-2\cd{\delta_e+\pi}/\pi$. Let $\delta_e'=\delta_e$ if $s_e=+1$
and $\delta_e'=\delta_e+\pi$ otherwise, and let $k$ be the number of
negative signs. Then $\sum_es_eE_e=3-(2/\pi)\sum_e\cd{\delta_e'}$ with
$\sum_e\delta_e'=\alpha+k\pi \pmod{2\pi}$. By the triangle inequality
on the circle, $\sum_e\cd{\delta_e'}\ge\cd{\alpha+k\pi}$, which is
$\rho$ for even $k$ and $\pi-\rho$ for odd $k$. Equality holds for
$\delta_1'=\delta_2'=0$, $\delta_3'=\alpha+k\pi$.
\end{proof}

For product $-1$ the bound of Eq.~\eqref{eq:compat} has moved from $1$
to $1+2\rho/\pi$, which is the curvature-modified Bell
inequality~\eqref{eq:main}. For product $+1$ the trivial bound $3$ is
lowered: the three pairs cannot all be perfectly correlated.

The inequalities~\eqref{eq:bounds} can also be read off from a known
result. Cut the triangle at Alice and carry the detector directions to
one site along the open chain $A\to B\to C\to A'$. All four outputs are
then functions of one random vector, and the correlation between $A'$
and $A$ is fixed by the geometry at $t=1-2\rho/\pi$. Setting it to $t$
in the eight four-cycle
inequalities~\cite{CHSH1969,Fine1982,Araujo2013} gives
$\sum_es_eE_e\le2+s_1s_2s_3\,t$, which is Eq.~\eqref{eq:bounds}. This
does not say whether the game reaches the whole slice, or what fixed
detector directions produce.

\begin{theorem}\label{thm:region}
(a) With fixed detector directions, a triple $(E_1,E_2,E_3)$ in the
cube $[-1,1]^3$ is recorded for some choice of directions if and only
if it lies on one of the planes (twelve for $0<\rho<\pi$)
\begin{equation}\label{eq:planes}
\sum_es_eE_e=
\begin{cases}
3-2\rho/\pi, & s_1s_2s_3=+1,\\[1mm]
1+2\rho/\pi\ \ \text{or}\ \ 1-2\rho/\pi, & s_1s_2s_3=-1.
\end{cases}
\end{equation}
(b) With mixed detector directions, the recorded triples fill the
polytope $P_\rho$ cut out of the cube by the eight
inequalities~\eqref{eq:bounds}. For $0<\rho<\pi$ it has fourteen facets
and twelve vertices; the vertices have two coordinates $E_i=s_i$,
$E_j=s_j$ equal to $\pm1$ and the third equal to $s_is_j(1-2\rho/\pi)$.
\end{theorem}
\begin{proof}
(a) With $d_e=\pi(1-E_e)/2$, Eq.~\eqref{eq:pair} says
$\delta_e=\sigma_ed_e \pmod{2\pi}$ for some signs $\sigma_e$, and by
Eq.~\eqref{eq:sum} the triple is recorded if and only if
\begin{equation}\label{eq:feas}
\sigma_1d_1+\sigma_2d_2+\sigma_3d_3=\alpha+2\pi m
\end{equation}
for some signs and some integer $m$. A triple $(d_1,d_2,d_3)$ that
solves Eq.~\eqref{eq:feas} also solves
$-\sigma_1d_1-\sigma_2d_2-\sigma_3d_3=-\alpha-2\pi m$, so the recorded
triples are the same for $\alpha$ and $-\alpha$. Taking
$\alpha\in(-\pi,\pi]$, one of the two equals $\rho$, so without loss of
generality $\alpha=\rho$. In terms of the correlations,
Eq.~\eqref{eq:feas} then reads
$\sum_e\sigma_eE_e=\sum_e\sigma_e-2\rho/\pi-4m$. For $0<\rho<\pi$ the
values in the range $[-3,3]$ are $3-2\rho/\pi$ and $-1-2\rho/\pi$ for
$\sigma_1\sigma_2\sigma_3=+1$, and $1-2\rho/\pi$ for
$\sigma_1\sigma_2\sigma_3=-1$. Multiplying the equation with value
$-1-2\rho/\pi$ by $-1$ turns it into one with sign product $-1$ and
value $1+2\rho/\pi$. This gives the planes of Eq.~\eqref{eq:planes}:
three values for each of four sign patterns, twelve in all. The cases
$\rho=0,\pi$ follow in the same way, with some of the planes
coinciding.
(b) The recorded triples are
the averages of those in (a), which lie in $P_\rho$ by
Theorem~\ref{thm:bounds}. The vertices of $P_\rho$ are as stated
(Supplementary Material), and each is recorded with fixed detector
directions: take $\delta_i,\delta_j\in\{0,\pi\}$ according to the signs
and $\delta_k=\alpha-\delta_i-\delta_j$.
\end{proof}

\begin{figure*}[t]
\includegraphics[width=0.97\textwidth]{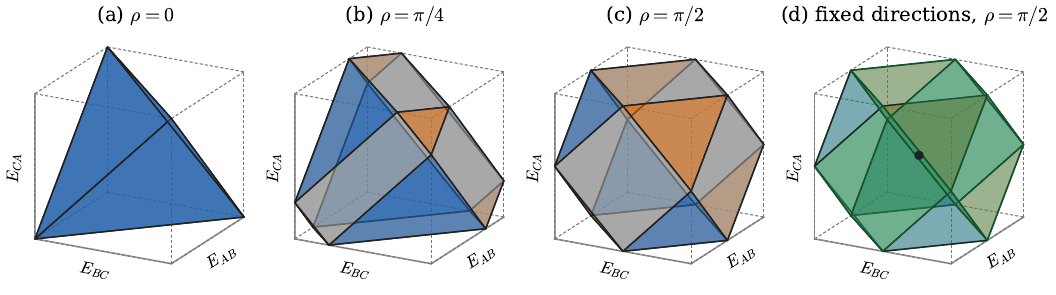}
\caption{\label{fig:region}(a)--(c) The polytope $P_\rho$ of correlation
triples that can be recorded, with mixed detector directions, on a
triangle whose holonomy has magnitude $\rho$. Blue facets belong to the
sign patterns $s_1s_2s_3=-1$, at $\sum_es_eE_e=1+2\rho/\pi$; at $\rho=0$
they bound the tetrahedron of triples that admit a joint distribution. Orange facets belong
to $s_1s_2s_3=+1$, at $\sum_es_eE_e=3-2\rho/\pi$. Gray facets lie on the
cube $|E_e|\le1$ (dashed). (d) The triples recorded with fixed detector
directions at $\rho=\pi/2$: the eight triangular facets of (c) and four
interior sheets (green) that meet at the origin (dot).}
\end{figure*}

At $\rho=0$ the twelve vertices merge in threes into the four corners
$s_1s_2s_3=+1$ of the cube and $P_0$ is the tetrahedron of
Eq.~\eqref{eq:compat}; at $\rho=\pi$ one obtains the opposite
tetrahedron. In between, $P_\rho$ has the combinatorics of a
cuboctahedron, which it becomes exactly at $\rho=\pi/2$
[Fig.~\ref{fig:region}(b),(c)]. The fixed-direction set of part (a)
consists of the eight triangular facets of $P_\rho$ and four sheets
$\sum_es_eE_e=1-2\rho/\pi$ that pass through its interior
[Fig.~\ref{fig:region}(d)].

\begin{corollary}\label{cor:infer}
A triple recorded with fixed detector directions determines $\rho$ up
to at most four values,
\begin{equation}\label{eq:cands}
\rho\in\bigl\{\cd{d_1+d_2+d_3},\ \cd{d_1+d_2+d_3-2d_e},\ e=1,2,3\bigr\},
\end{equation}
with $d_e=\pi(1-E_e)/2$; the sign of $\alpha$ is not determined. In
particular the triangle can have zero holonomy only if the triple
satisfies one of the inequalities~\eqref{eq:compat} with equality.
\end{corollary}

This follows from Eq.~\eqref{eq:feas}, and it separates two questions
that the inequalities merge. A fixed-direction triple strictly inside
the tetrahedron violates nothing, since it has a joint distribution,
and yet it cannot have been recorded on a triangle without holonomy.
The origin is the cleanest case: $(E_1,E_2,E_3)=(0,0,0)$ has
$d_e=\pi/2$ for every edge, all four candidates coincide, and
$\rho=\pi/2$. With mixed directions the same triple is available at
$\rho=0$. The exact set therefore carries information that its convex
hull, and with it the inequalities, discard. Every candidate in Eq.~\eqref{eq:cands} obeys
\begin{equation}\label{eq:robust}
\left|\rho-\frac{\pi}{2}\right|\le\frac{\pi}{2}\sum_e|E_e|,
\end{equation}
so simultaneous confidence bounds that guarantee $\sum_e|E_e|<1$
certify a nonzero holonomy under the fixed-direction model.

As an example, let $A$ be the north pole of the unit sphere and $B$,
$C$ two points on the equator a quarter turn apart, a triangle of the
kind shown in Fig.~\ref{fig:sphere}. It has three right angles, so
$\alpha=\pi/2$. Let Bob and Charlie calibrate with Alice and point
their detectors along their angular zeros, as she does. Then
$\delta_1=\delta_3=0$ and $E_{AB}=E_{AC}=1$, while
Eq.~\eqref{eq:sum} leaves $\delta_2=\pi/2$: Bob's detector direction,
sent to Charlie along the equator, arrives at a right angle to
Charlie's, and $E_{BC}=0$. The left side of Eq.~\eqref{eq:main} is $2$,
equal to the bound and larger than the flat value by $1$.

The calibration procedure reads the holonomy on any triangle and
removes the ambiguity in Corollary~\ref{cor:infer}. After calibration,
with all three detectors at their zeros, the direct correlation
between Bob and Charlie is $E_{BC}=1-2\rho/\pi$. If the vectors exchanged
between them are instead sent by way of Alice, the loop retraces its own
edges and the calibrated detectors give $E_{BC}=1$: the reduced
correlation is a property of the route, not of the detectors. If Charlie
then turns his detector counterclockwise by a quarter turn, the direct
correlation becomes
\begin{equation}\label{eq:sign}
E_{BC}'=\sgn(\alpha)\left(1-\frac{2}{\pi}\left|\rho-\frac{\pi}{2}\right|\right),
\end{equation}
with $\alpha$ taken in $(-\pi,\pi)$, which gives the sign.

\emph{Three or more dimensions.} The confinement of fixed-direction
data to sheets is a property of surfaces. Let the parties sit on an
oriented Riemannian manifold of dimension $D\ge3$, let a detector report
$\sgn(u\cdot\lambda)$ for a unit direction $u$ and a vector $\lambda$
uniform on the sphere of tangent directions, and let $n$ parties be
joined in a closed chain whose holonomy is a rotation $H$ with rotation
angles $\omega_j\in[0,\pi]$ (an angle $0$ is included when $D$ is odd).
Write $\beta_{\min}$ and $\beta_{\max}$ for the smallest and largest of
them.

\begin{theorem}\label{thm:highD}
For $D\ge3$, the $n$-tuples of correlations recorded with fixed
detector directions are exactly the points of the cube $[-1,1]^n$ that
satisfy
\begin{equation}\label{eq:highD}
\sum_{e=1}^{n}s_eE_e\le
\begin{cases}
n-2\beta_{\min}/\pi, & \prod_es_e=+1,\\[1mm]
n-2+2\beta_{\max}/\pi, & \prod_es_e=-1.
\end{cases}
\end{equation}
This set is convex, and mixing detector directions adds nothing to it.
\end{theorem}

The proof (Supplementary Material) follows the chain of arcs described
in the Introduction; on a surface its closing condition is the single
equation~\eqref{eq:feas}, which produces the sheets. For
$D=3$ and a rotation by $\omega$, $\beta_{\min}=0$ and
$\beta_{\max}=\omega$: the patterns with product $+1$ are blind to the
holonomy, because the rotation axis is carried to itself, and the
bound $n-2$ becomes $n-2+2\omega/\pi$. For $D=2$ the same expressions
with $\beta_{\min}=\beta_{\max}=\rho$ are sharp for any $n$ but describe
only the convex hull.

With $H$ the identity the set~\eqref{eq:highD} is the whole polytope of
correlations that admit a joint distribution. For $D\ge3$, therefore, a
single fixed-direction record can rule out trivial holonomy only if it
violates one of those inequalities, and averaging over detector directions
loses nothing. On a surface averaging can erase the evidence, as the
record $(0,0,0)$ shows.

\section{Summary and conclusions}\label{sec:disc}

We studied a tripartite Bell-type game in which the parties share
classical random vectors by parallel transport. On a plane, Bell's
inequality is the triangle inequality for arcs on a circle. Curvature
modifies it: on a curved surface the bound obeyed by the game is raised
by $2\rho/\pi$, with $\rho$ set by the curvature the triangle encloses.
On a surface, fixed detectors can reveal that curvature even when the
correlations obey Bell's inequality; in three or more dimensions, only
a violation can reveal it.

We now ask what allows the game to exceed Bell's bound, and what this
implies for Bell experiments. Inequality~\eqref{eq:bell} is
derived for three quantities with a joint distribution. In the game on
a curved manifold no such three quantities are defined. Charlie's
output on a vector that originated with Bob depends on the route: along
$BC$ it is $\sgn\cos(\lambda+\tau_{CB}-\theta_C)$, with $\lambda$ the
angle of the vector at $B$, and by way of $A$ it would be
$\sgn\cos(\lambda+\tau_{CB}-\alpha-\theta_C)$. What fails at $\rho>0$ is the
assumption that a detector's reading on the same vector is one quantity
regardless of the edge in use. In the language of contextuality the
game is a three-cycle
scenario~\cite{LiangSpekkensWiseman2011,Araujo2013}, and the excess
measures the failure of the three pair distributions to be marginals of
one.

Bell's theorem is therefore untouched. If one oven sends a vector to
all three parties, or to two parties who each choose among several
settings, the outputs are functions of one hidden variable, a joint
distribution exists, and the usual bounds hold on any manifold;
curvature then enters only in deciding which detector directions count
as aligned. For the quantum singlet in a gravitational field,
likewise, transport along the particles' world lines changes which
pairs of measurement directions show perfect
anticorrelation~\cite{BorzeszkowskiMensky2000,TerashimaUeda2004}.

The manifold appears in Theorems~\ref{thm:bounds}
and~\ref{thm:region} through $\rho$ alone. The edges need not be
geodesics, and the curvature need not be nonzero where the vectors
travel. The triangle need not even bound a disk: three parties on a
cone whose routes encircle the apex are in a locally flat region and
have $\alpha$ equal to the deficit angle.

That contextual correlations have the structure of a holonomy is known
at the formal level~\cite{AbramskyBrandenburger2011,Montanhano2021}.
Geometric phases have also been invoked in models of the Bell and
Clauser-Horne-Shimony-Holt experiments in which the comparison between
the two detector settings itself acquires a
phase~\cite{Oaknin2020,OKH2025}. Here the transport is fixed by the
geometry and is independent of the settings, and we draw no conclusion
about those models.

\bibliography{refs}

\clearpage
\onecolumngrid
\begin{center}
\textbf{\large Supplementary Material}
\end{center}
\twocolumngrid
\setcounter{equation}{0}
\renewcommand{\theequation}{S\arabic{equation}}
\setcounter{figure}{0}
\renewcommand{\thefigure}{S\arabic{figure}}

\begin{figure}[b]
\includegraphics[width=0.74\columnwidth]{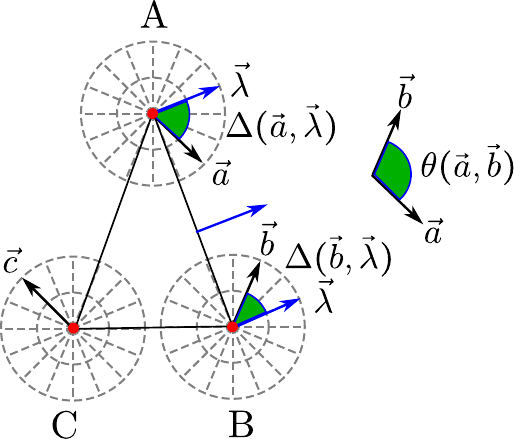}
\caption{\label{fig:plane}The tripartite game played on a plane. Alice,
Bob and Charlie sit at the vertices $A$, $B$ and $C$ of a triangle,
with detector directions $\vec a$, $\vec b$ and $\vec c$. In each round
the oven at one location (here Alice's) generates a random unit vector
$\vec\lambda$ and transmits a copy along an edge (here to Bob). The two
parties report one bit each, according to Eq.~\eqref{eq:response},
which depends only on the angle $\Delta$ between the local detector
direction and the detected vector.}
\end{figure}

\emph{Closed chains of $n$ parties on a surface.} Let $n$ parties be
joined in a closed chain with edge offsets $\delta_1,\dots,\delta_n$, so
that $\sum_e\delta_e=\alpha \pmod{2\pi}$ and any $n-1$ of the offsets are
free. The proof of Theorem~\ref{thm:bounds} applies without change and
gives
\begin{equation}\label{eq:ncycle}
\sum_{e=1}^{n}s_eE_e\le n-\frac{2}{\pi}\cd{\alpha+k\pi},
\end{equation}
with $k$ the number of negative signs, attained when all of the shifted
phase is placed on one edge. The right side is $n-2\rho/\pi$ for even
$k$ and $n-2+2\rho/\pi$ for odd $k$. As in the main text, these are the
$(n+1)$-cycle inequalities~\cite{Araujo2013} with the closing
correlation fixed at $t=1-2\rho/\pi$.

We now show that the inequalities~\eqref{eq:ncycle} and the cube
describe the convex hull of the recorded $n$-tuples, which for $n=3$ is
Theorem~\ref{thm:region}(b). The $(n+1)$-cycle polytope, cut out by the
cycle inequalities and the cube, has as vertices the sign vectors
$v\in\{\pm1\}^{n+1}$ with $\prod_iv_i=+1$~\cite{Araujo2013}. Two
vertices joined by an edge differ in exactly two entries. If they
differed in four or more, exchanging two of the differing entries
between them would give a second pair of vertices with the same
midpoint, and the segment could not be an edge. Let $|t|<1$. A vertex
of the slice at closing correlation $t$ lies on an edge whose endpoints
differ in the closing entry, and hence in exactly one other entry $k$.
It has $E_e=s_e=\pm1$ for $e\ne k$ and, by linear interpolation,
$E_k=t\prod_{e\ne k}s_e$. This $n$-tuple is recorded with fixed
detector directions: take $\delta_e\in\{0,\pi\}$ according to the signs for
$e\ne k$ and put the remaining phase on edge $k$. The slice is
therefore the convex hull. For $t=\pm1$ the slice is a face of the
cycle polytope, its vertices are sign vectors, and the same
construction applies. For $n=3$ and $|t|<1$ the vertices are the twelve
points of Theorem~\ref{thm:region}(b), and the planes through them are
the eight triangular facets of Eq.~\eqref{eq:bounds} and six
rectangular facets on the cube.

\emph{Closed chains of arcs on a sphere.} We use the following fact
about spherical polygons~\cite{KapovichMillson1999,MondelloPanov2016},
for which we include a short argument. Arcs of lengths $a_1,\dots,a_m\in[0,\pi]$,
$m\ge3$, can be joined end to end into a closed chain on the unit
two-sphere (degenerate chains allowed) if and only if
$x_i=1-2a_i/\pi$ satisfy
\begin{equation}\label{eq:poly}
\sum_{i=1}^{m}g_ix_i\le m-2
\end{equation}
for all signs $g_i=\pm1$ with an odd number of minus signs. For $m=3$
these are the conditions $a_i\le a_j+a_k$ and $a_1+a_2+a_3\le2\pi$ for
a spherical triangle. For $m\ge4$, cutting along a diagonal shows that
the chain exists if and only if, for some $c\in[0,\pi]$, the arcs
$(a_1,\dots,a_{m-2},c)$ close up and the arcs $(c,a_{m-1},a_m)$ close
up; the two pieces can always be joined, since any two arcs of equal
length on the sphere are related by a rotation. By induction, with
$y=1-2c/\pi$, the first condition is $y\le m-3-s\cdot x'$ for patterns
$s$ on the first $m-2$ arcs with product $-1$ and $y\ge s\cdot
x'-(m-3)$ for those with product $+1$. The second is $y\le1-r\cdot
x''$ and $y\ge r\cdot x''-1$ for patterns $r$ on the last two arcs
with product $-1$ and $+1$. A value $y\in[-1,1]$ exists if and only if
every lower bound is at most every upper bound. A lower bound from one
piece and an upper bound from the other give $s\cdot x'+r\cdot
x''\le m-2$ with $\prod s\prod r=-1$, which is Eq.~\eqref{eq:poly}. All
other pairs hold automatically for $|x_i|\le1$: two patterns of
opposite product on the same arcs differ in at least one entry, so the
sum of their two inequalities follows from the cube, and the pairs
involving $y=\pm1$ are trivial. The argument uses the dimension of the sphere only at $m=3$, and three
points always lie on a great two-sphere, so the same conditions hold on
the unit sphere $S^k$ for every $k\ge2$.

\emph{Proof of Theorem~\ref{thm:highD}.} For two detectors whose axes,
brought to one site by transport along the edge, make an angle
$\vartheta\in[0,\pi]$, the reports differ with probability $\vartheta/\pi$ in
any dimension~\cite{GoemansWilliamson1995}, so $E=1-2\vartheta/\pi$.
Transport the axes of the $n$ detectors to the first site along the
open chain. The edges $e<n$ then compare $u_e$ with $u_{e+1}$, and the
last compares $u_n$ with $Hu_1$. An $n$-tuple with angles $\vartheta_e$ is
therefore recorded with fixed detector directions if and only if there is a unit
vector $u$ such that arcs of lengths $\vartheta_1,\dots,\vartheta_n$ join $u$
to $Hu$ on the sphere of directions. Such a chain, together with an arc
of length $\beta(u)=\arccos(u\cdot Hu)$, is a closed chain; conversely a
closed chain with these $n+1$ lengths on a two-sphere, which fits in
the sphere of directions for $D\ge3$, can be rotated so that its last
arc runs from $Hu$ to $u$. Decomposing $u$ along the invariant planes
and axes of $H$ gives $u\cdot Hu=\sum_jw_j\cos\omega_j$ with weights
$w_j\ge0$ that sum to one, so $\beta(u)$ takes every value in
$[\beta_{\min},\beta_{\max}]$. By Eq.~\eqref{eq:poly} with $m=n+1$, the
tuple is recorded if and only if some $t\in[t_{\min},t_{\max}]$, with
$t_{\min}=1-2\beta_{\max}/\pi$ and $t_{\max}=1-2\beta_{\min}/\pi$,
satisfies $t\le n-1-s\cdot E$ for the patterns with product $-1$ and
$t\ge s\cdot E-(n-1)$ for those with product $+1$. Comparing these
bounds with $t_{\min}$ and $t_{\max}$ gives Eq.~\eqref{eq:highD}.
Comparing them with each other gives nothing new, by the argument used
for the diagonal above. The set is an intersection of half-spaces and
hence convex. For $D=3$, $u\cdot Hu=\cos\omega+(1-\cos\omega)(u\cdot\hat
k)^2$ for a rotation by $\omega$ about $\hat k$, so $\beta$ ranges over
$[0,\omega]$. For $D=2$ the chain lies on a circle, the spherical
construction is unavailable, and the same inequalities describe only
the convex hull of the recorded tuples.

\emph{Numerical checks.} A script that checks the numbered results of
the Letter and of this supplement numerically, including explicit
parallel transport on the sphere, is included with the submission.

\end{document}